\documentclass[11pt]{article}
\usepackage[utf8]{inputenc}
\usepackage[T1]{fontenc}
\usepackage{lmodern}
\usepackage[letterpaper,margin=1in]{geometry}
\usepackage{amsmath,amssymb,amsthm,mathtools,bm}
\usepackage{graphicx}
\usepackage{booktabs}
\usepackage{array}
\usepackage{xcolor}
\usepackage[skip=6pt]{caption}
\usepackage[authoryear,round]{natbib}
\usepackage[colorlinks=true,linkcolor=blue!60!black,citecolor=blue!60!black,urlcolor=blue!60!black]{hyperref}

\theoremstyle{plain}
\newtheorem{theorem}{Theorem}
\newtheorem{proposition}{Proposition}
\newtheorem{corollary}{Corollary}

\theoremstyle{definition}
\newtheorem{assumption}{Assumption}

\theoremstyle{remark}

\makeatletter
\renewcommand*\l@section[2]{%
  \ifnum \c@tocdepth >\z@
    \addpenalty\@secpenalty
    \addvspace{1.0em \@plus\p@}%
    \setlength\@tempdima{2.1em}%
    \begingroup
      \parindent \z@ \rightskip \@pnumwidth
      \parfillskip -\@pnumwidth
      \leavevmode \bfseries
      \advance\leftskip\@tempdima
      \hskip -\leftskip
      #1\nobreak\hfil \nobreak\hb@xt@\@pnumwidth{\hss #2}\par
    \endgroup
  \fi}
\makeatother

\newcommand{\E}{\mathbb{E}}
\newcommand{\R}{\mathbb{R}}
\newcommand{\Pn}{\mathbb{P}_n}
\newcommand{\calP}{\mathcal{P}}
\newcommand{\calW}{\mathcal{W}}
\newcommand{\calX}{\mathcal{X}}

\newcommand{\calC}{\mathcal{C}}
\newcommand{\calM}{\mathcal{M}}
\newcommand{\calA}{\mathcal{A}}
\newcommand{\calE}{\mathcal{E}}
\newcommand{\calR}{\mathcal{R}}
\newcommand{\T}{\top}
\newcommand{\bX}{\bm{X}}
\newcommand{\bx}{\bm{x}}
\newcommand{\bphi}{\bm{\phi}}
\newcommand{\tphi}{\tilde{\bm{\phi}}}
\newcommand{\bs}{\bm{s}}
\newcommand{\ts}{\tilde{\bm{s}}_T}
\newcommand{\bbeta}{\bm{\beta}}
\newcommand{\bM}{\bm{M}}
\newcommand{\bb}{\bm{b}}
\newcommand{\bpsi}{\bm{\psi}}
\newcommand{\bvartheta}{\bm{\vartheta}}
\newcommand{\bSigma}{\bm{\Sigma}}

\newcommand{\bZ}{\bm{Z}}
\newcommand{\bu}{\bm{u}}

\newcommand{\bgamma}{\bm{\gamma}}
\newcommand{\bfeta}{\bm{\eta}}
\newcommand{\ip}[2]{\langle #1, #2 \rangle}
\newcommand{\norm}[1]{\lVert #1 \rVert}

\DeclareMathOperator{\Var}{Var}

\newcommand{\idDeltaSq}{0.499}
\newcommand{\idEssBound}{66.7}
\newcommand{\idEssMax}{66.5}
\newcommand{\idEssMaic}{62.1}
\newcommand{\idRsqLin}{95.5}
\newcommand{\idSigmaPerp}{2.71}
\newcommand{\idCenter}{31.41}
\newcommand{\idMaic}{31.32}
\newcommand{\idMaicL}{30.53}
\newcommand{\idMaicU}{32.27}
\newcommand{\idHalfL}{29.52}
\newcommand{\idHalfU}{33.19}
\newcommand{\idThetaA}{31.32}
\newcommand{\idThetaB}{30.38}
\newcommand{\idThetaC}{32.24}
\newcommand{\idThetaD}{31.39}
\newcommand{\idBreakEss}{56.3}
\newcommand{\idValRsq}{0.72}
\newcommand{\idValRsqOther}{0.01}
\newcommand{\geoNoFloorL}{26.29}
\newcommand{\geoNoFloorU}{34.30}
\newcommand{\geoNoFloorN}{200{,}000}
\newcommand{\geoNoFloorAtoms}{9}
\newcommand{\geoLogicL}{29.09}
\newcommand{\geoLogicU}{33.12}
\newcommand{\geoFrechetHi}{0.328}
\newcommand{\idZeroMin}{14}
\newcommand{\idZeroMax}{23}
\newcommand{\simReps}{5{,}000}
\newcommand{\simCenter}{31.41}
\newcommand{\simMaicAMin}{92.3}
\newcommand{\simMaicAMax}{94.8}
\newcommand{\simMaicWorstOneFour}{81.5}
\newcommand{\simMaicWorstTwoFour}{42.5}
\newcommand{\simMaicWorstLogitFour}{80.7}
\newcommand{\simMaicBcdMin}{90.9}
\newcommand{\simUnionMinSmall}{94.7}
\newcommand{\simUnionMinFull}{98.2}
\newcommand{\simWrongMin}{75.3}
\newcommand{\simLogicMin}{96.8}
\newcommand{\simLenSmall}{33}
\newcommand{\simLenFull}{73}
\newcommand{\simOracleSmallLo}{7}
\newcommand{\simOracleSmallHi}{7}
\newcommand{\simOracleFullLo}{4}
\newcommand{\simOracleFullHi}{40}
\newcommand{\simLogicExtra}{12}
\newcommand{\locWaldMin}{86.3}
\newcommand{\locUnionMin}{96.9}
\newcommand{\appN}{2{,}000}
\newcommand{\appRespActive}{53.1}
\newcommand{\appRespControl}{18.0}
\newcommand{\appThreshold}{25}
\newcommand{\appThresholdSe}{2.0}
\newcommand{\appDeltaSq}{0.44}
\newcommand{\appEssBound}{69.2}
\newcommand{\appEssMax}{69.1}
\newcommand{\appEssMaic}{65.8}
\newcommand{\appMaic}{32.3}
\newcommand{\appMaicLo}{27.6}
\newcommand{\appMaicHi}{37.0}
\newcommand{\appReg}{31.3}
\newcommand{\appLfifty}{26.4}
\newcommand{\appUfifty}{36.6}
\newcommand{\appCiLofifty}{21.4}
\newcommand{\appCiHififty}{42.2}
\newcommand{\appSigma}{7.0}
\newcommand{\appSigmaSe}{1.7}
\newcommand{\appCellL}{0.28}
\newcommand{\appCellU}{0.00}
\newcommand{\appCellMaic}{0.15}
\newcommand{\appCellSource}{0.08}
\newcommand{\appFrechetLo}{0}
\newcommand{\appFrechetHi}{0.33}
\newcommand{\appLnone}{24.6}
\newcommand{\appUnone}{36.6}
\newcommand{\appCiLonone}{19.4}
\newcommand{\appCiHinone}{42.0}
\newcommand{\appRichL}{26.3}
\newcommand{\appRichU}{36.8}
\newcommand{\appDropL}{30.9}
\newcommand{\appDropU}{32.3}
\newcommand{\appGammaTop}{7.0}
\newcommand{\appGammaTopSe}{1.7}
\newcommand{\appGammaOtherZ}{0.6}
\newcommand{\appBreakdownText}{The estimated lower bound exceeds the comparator's effect for floors above $42.5\%$ of $n$. Allowing for sampling error in both trials, the MAIC interval for the difference from the comparator is $[1.1,\ 13.4]$ percentage points. The union interval for the difference includes zero at every floor, from $66.1\%$ of $n$, where the curve starts, downward. At the $50\%$ floor it is $[-5.0,\ 18.4]$, and with no floor $[-7.0,\ 18.3]$. The advantage that MAIC reports is therefore not established once the unreported joint distribution is allowed for, even for targets as close to the source as the MAIC weights assume (ESS $65.8\%$).}
\newcommand{\simHalfWidth}{1.8}
\newcommand{\simMaicSeSmall}{6.6}
\newcommand{\simMaicSeMid}{3.4}
\newcommand{\simMaicSeBig}{1.7}
\newcommand{\appCalFloor}{62.1}
\newcommand{\appCalL}{28.7}
\newcommand{\appCalU}{34.3}
\newcommand{\appCalCiLo}{24.1}
\newcommand{\appCalCiHi}{39.2}

\def\spacingset#1{\renewcommand{\baselinestretch}{#1}\small\normalsize}

\spacingset{1}

\begin{document}
\addtocontents{toc}{\protect\setcounter{tocdepth}{-1}}
\title{\bf Sharp Bounds and Inference for Treatment Effects in a Population Known Only Through Aggregate Data}
\author{Xin Luo\thanks{Pfizer AS, Drammensveien 288, 0283 Oslo, Norway.} \and Margaret Gamalo\thanks{Pfizer Inc., 500 Arcola Road, Collegeville, Pennsylvania 19426, U.S.A.}}
\date{}
\maketitle

\bigskip
\begin{abstract}
We consider indirect treatment comparisons that carry an effect from a trial with individual participant data to a population known only through aggregate data. They do not determine the target's joint covariate distribution, so the transported effect is only partially identified. Under any convex restriction on the target-to-source density ratio the bounds solve a small convex program, and restrictions on its dispersion and on its smoothness belong to one family. Under a floor on the effective sample size, the identified interval is a chord of a convex body between a concentration ellipsoid of the source and the convex hull of its support. It lies within a regression estimate plus or minus the root of the divergence the data leave unexplained times the standard deviation of the non-linear part of the conditional effect. The geometry gives the floor at which a conclusion fails and the value of a further summary, such as a published control-arm response. We derive the efficient influence function of each endpoint and, for a prespecified working model, a uniformly valid confidence interval. In simulations it keeps its level at nearly oracle length for a small working model, whereas coverage of the matching-adjusted interval falls as trials grow.
\end{abstract}

\noindent%
\bigskip
\spacingset{1.2}

\section{Introduction}
\label{sec:intro}

Many decisions in drug development and health technology assessment rest on a comparison that no trial has made. A sponsor holds individual participant data (IPD) from its own randomized trial, the source, and has to say how its treatment would have performed in the population of a competitor's trial or of a reimbursement jurisdiction, the target. The target is known only through published aggregate data, that is, summaries of patient characteristics and of outcomes. The same problem arises in population-adjusted indirect comparisons and in transportability, see for example \citet{phillippo2018} and \citet{dahabreh2020}.

The standard tools are weighting methods that reproduce the covariate summaries. We let $\bX$ denote baseline covariates and let $\bs_T = \E_T\{\bphi(\bX)\}$ collect these summaries, for a known feature vector $\bphi$. Matching-adjusted indirect comparison \citep[MAIC;][]{signorovitch2010} weights participant $i$ by $\exp\{\bm{\alpha}^\T\bphi(\bX_i)\}$, with $\bm{\alpha}$ chosen so that the weighted source means of $\bphi$ equal $\bs_T$. Two facts about such methods are well understood. First, each is consistent under a modeling assumption, MAIC when the log density ratio of the two populations is linear in $\bphi$, and every estimator whose weights balance $\bphi$ exactly when the conditional effect is linear in $\bphi$ \citep{zhao2017,cheng2023}. Second, the weights are not unique. Many non-negative weightings reproduce $\bs_T$, and \citet{jackson2021} use this freedom to increase the effective sample size (ESS). Methods that average an outcome model over the target need its joint covariate distribution and assume one, usually the published margins with the correlations seen in the IPD \citep{remiro2022}.

What is missing is a treatment of the case where neither assumption holds. The summaries then leave the joint covariate distribution of the target, and thereby the transported effect, undetermined. Weightings that match them give different answers, but current practice reports one of them, and its interval reflects sampling error only. This is a partial identification problem \citep{manski2003partial}, and the natural response is to report the set of values of the estimand that are compatible with what is known. With no restriction beyond the summaries, the sharp bounds solve a classical moment problem \citep{kemperman1968}. They depend on the source only through its support. To obtain useful bounds one has to specify how far from the source the target may be.

In this article we index the identified set by a floor on the ESS of the weights, which every MAIC analysis already reports. For each estimand the method reconstructs the two extremal target populations, the least and the most favorable, among those that reproduce the summaries and respect the floor, and reports the interval between them. We call this bidirectional distributional reconstruction (BDR). That published summaries identify a set and not a point has been noted for external controls by \citet{saha2026}, under restrictions on smoothness. Our contribution is a framework that contains both kinds of restriction, the sharp characterization under an ESS floor and the tools that follow, in four parts. First, under any convex restriction the sharp bounds solve a convex program in $K+1$ variables without discretizing the covariate space (Theorem~\ref{thm:identification}), and the ESS floor and a kernel-norm restriction on smoothness are two members of one family (Proposition~\ref{prop:ellipsoid}). Under an ESS floor the bounds lie within a linear-regression estimate plus or minus $(\rho^2 - \Delta^2)^{1/2}\sigma_\perp$, where $\rho^2$ is the budget implied by the floor, $\Delta^2$ is the Mahalanobis distance between the target summaries and the source means, and $\sigma_\perp$ is the standard deviation of the component of the conditional effect that is not linear in the reported features. They equal these limits when the corresponding weights are non-negative. Geometrically, the identified interval is the chord, above the published summaries, of a convex body that lies between a concentration ellipsoid of the source and the convex hull of its support (Proposition~\ref{prop:geometry}). Second, the same geometry gives the ESS floor at which a conclusion fails, a Mahalanobis distance (Corollary~\ref{cor:breakdown}), and the value of an additional summary. Disclosing the target mean of a further feature shrinks the closed-form interval by at least the factor $(1 - R^2)^{1/2}$, where $R$ is a partial correlation that can be estimated from the source trial (Theorem~\ref{thm:value}). The published response of a common control arm is such a summary (Section~\ref{sec:outcomes}). Third, we derive the efficient influence function of each bound, and the efficient estimator is the doubly robust estimate of the effect in the corresponding reconstructed population (Theorem~\ref{thm:efficient}). The bounds are, however, not smooth functionals at point identification. For a prespecified working model of the conditional effect we give a confidence interval that is valid uniformly in the size of the non-linear part, and an interval that needs no floor when the suspected effect modifier is a cross-classification of reported categories (Theorem~\ref{thm:ci}). Fourth, simulations show when the unreported joint distribution matters. The MAIC interval covers the target that MAIC assumes, but its coverage for other targets with the same summaries falls as the trial grows, whereas the proposed intervals keep their level at a length close to that of an oracle who knows the extremal targets.

\emph{Related work.} MAIC and its relatives are reviewed by \citet{phillippo2018} and \citet{remiro2021}. Sensitivity analyses in this literature address unmeasured effect modifiers \citep{nie2021,huang2024}, whereas the ambiguity studied here is present even when every effect modifier is measured. Closest in aim is \citet{saha2026}, who consider a single-arm trial with summary data from an external control group and report the range of the effect over densities that match the summaries and whose ratio to the trial density is smooth. Three of their four classes of densities are convex and thereby covered by Theorem~\ref{thm:identification}, and their kernel-norm class is an ellipsoid of the same kind as the ESS floor (Proposition~\ref{prop:ellipsoid}, and Sections~S2.3 and~S6.5 of the supplement). What the floor adds is a metric with no kernel or bandwidth to choose, a scale that MAIC analyses already report, an explicit program with its extremal weights, and inference. They show that the plug-in range has a first-order bias when the extremal weighting is not unique and correct it by sample splitting, whereas our union interval is valid uniformly in that case. They also remark that the value of the summaries depends on which ones are available and on the outcome regression. Theorem~\ref{thm:value} quantifies it for a named further summary through a partial correlation that the source trial estimates, and Corollary~\ref{cor:breakdown} gives the floor at which a conclusion fails. Related bounds for a population mean over sampling weights restricted to a range, or also to known population moments, are given by \citet{aronow2013} and \citet{tudball2023}. Sensitivity models defined by a divergence, with finite-dimensional duals and debiased estimators, are studied for unmeasured confounding by \citet{jin2026} and for the worst subpopulation of a given size by \citet{jeong2020}. Theorem~\ref{thm:bounds} is an instance of the same duality \citep{bental2013}. Bounds on an expectation given finitely many moments, and their description through convex hulls, are classical \citep{karlin1966,kemperman1968}, and the closed form is the Cauchy--Schwarz inequality behind the variance bound of \citet{chapman1951}, of the kind used in omitted-variable-bias analysis \citep{cinelli2020}. Section~S1 gives a fuller account.

The remainder of this article is organized as follows. In Section~\ref{sec:setup} we introduce the setup and the bounds under a general restriction, and in Section~\ref{sec:bounds} we give the sharp bounds under an ESS floor, their geometry and other restrictions. In Sections~\ref{sec:tools} and~\ref{sec:inference} we discuss tools for decisions and inference. In Sections~\ref{sec:numerical} and~\ref{sec:application} we present a simulation study and an illustration with simulated trial data, and finally we give some closing remarks in Section~\ref{sec:discussion}.

\section{Setup and Bounds Under a General Restriction}
\label{sec:setup}

\subsection{Data, estimand and assumptions}
We let $\bX \in \calX \subseteq \R^d$ be baseline covariates of any type, $A \in \{0,1\}$ randomized treatment and $Y$ an outcome with potential outcomes $Y(0)$ and $Y(1)$. The source trial provides $n$ independent copies of $(\bX, A, Y)$ from a distribution $P_S$, with $A$ independent of $\{\bX, Y(0), Y(1)\}$ and $\pi = P_S(A = 1)$ known. The target population $P_T$ is observed only through $\bs_T = \E_T\{\bphi(\bX)\} \in \R^K$, where $\bphi = (\phi_1, \ldots, \phi_K)^\T$ is a vector of known features. Any published summary that is linear in $P_T$ has this form: a mean, a standard deviation (through a second moment), a proportion, or a cell of a cross-tabulation. We let $\tau(\bx) = \E_S\{Y(1) - Y(0) \mid \bX = \bx\}$ be the conditional effect in the source. The estimand is the average effect in the target, $\theta_T = \E_T\{Y(1) - Y(0)\}$. An anchored indirect comparison subtracts from $\theta_T$ the published effect of the competitor against the common control, which has its own standard error.

\begin{assumption}[Conditional transportability]
\label{ass:transport}
$\E_T\{Y(1) - Y(0) \mid \bX\} = \tau(\bX)$ almost surely under $P_T$.
\end{assumption}
\begin{assumption}[Overlap]
\label{ass:overlap}
$P_T$ is absolutely continuous with respect to $P_S$, with density ratio $w = dP_T/dP_S$.
\end{assumption}
\begin{assumption}[Regularity]
\label{ass:regularity}
$\tau, \phi_1, \ldots, \phi_K \in L_2(P_S)$, and $1, \phi_1, \ldots, \phi_K$ are linearly independent in $L_2(P_S)$.
\end{assumption}

Assumption~\ref{ass:transport} says that $\bX$ contains all effect modifiers whose distribution differs between the populations. It is the assumption under which anchored MAIC is used, on the scale of the difference of means, and it cannot be tested with these data. Under Assumptions~\ref{ass:transport} and~\ref{ass:overlap} we have $\theta_T = \E_S\{w(\bX)\tau(\bX)\}$. Note that every result below holds with $\tau$ replaced by any function in $L_2(P_S)$, for example an arm-specific regression in an unanchored comparison (Section~S5.9), which then needs all prognostic factors in $\bX$.

We write $\tphi = (1, \bphi^\T)^\T$, $\ts = (1, \bs_T^\T)^\T$, $\ip{u}{v} = \E_S\{u(\bX)v(\bX)\}$, $\norm{u} = \ip{u}{u}^{1/2}$ and $\bM = \E_S(\tphi\tphi^\T)$. The density ratios compatible with the summaries form the convex set
\begin{equation}
\label{eq:W}
\calW = \left\{ w: \calX \to [0, \infty) \;:\; \E_S\{w(\bX)\tphi(\bX)\} = \ts \right\},
\end{equation}
and $\Theta_\infty = \{\E_S(w\tau) : w \in \calW\}$, over the $w$ with $w\tau$ integrable, is the sharp identified set for $\theta_T$. Thus, each of its points is the value of $\theta_T$ under a target distribution consistent with everything observed, and no other value is. It is an interval with endpoints $L_\infty$ and $U_\infty$. We decompose
\begin{equation}
\label{eq:decomp}
\tau = \tau_\parallel + \tau_\perp, \qquad \tau_\parallel = \bbeta_\circ^\T\tphi, \qquad \bbeta_\circ = \bM^{-1}\E_S(\tphi\tau),
\end{equation}
so that $\tau_\parallel$ is the least-squares regression of the conditional effect on the reported features, and $\sigma_\perp = \norm{\tau_\perp}$ is the standard deviation of the part that this regression does not capture.

\subsection{The identified set under a restriction on the weights}
\label{sec:restriction}
What is believed about the target beyond its summaries enters as a restriction on the density ratio. We call a convex set $\calR$ of non-negative functions $w$ with $w\tphi$ and $w\tau$ integrable a restriction, and we let $U_\calR$ and $L_\calR$ be the supremum and the infimum of $\E_S(w\tau)$ over $\calW_\calR = \calW \cap \calR$. Moreover, we let $h_\calR(u) = \sup_{w \in \calR}\E_S(wu)$ denote the support function of $\calR$, and $\calC_\calR = \{\E_S(w\tphi) : w \in \calR\}$ its set of moment vectors.

\begin{theorem}[Bounds under a convex restriction]
\label{thm:identification}
Suppose Assumption~\ref{ass:regularity} holds and $\calW_\calR \ne \emptyset$.
\begin{enumerate}
\item[(i)] The values $\E_S(w\tau)$, $w \in \calW_\calR$, form an interval, which is the point $\bbeta_\circ^\T\ts$ when $\sigma_\perp = 0$.
\item[(ii)] For every $\bbeta \in \R^{K+1}$, $U_\calR \le \bbeta^\T\ts + h_\calR(\tau - \bbeta^\T\tphi)$. If $\ts$ is a relative interior point of $\calC_\calR$ and $U_\calR < \infty$, then
\begin{equation}
\label{eq:gendual}
U_\calR = \min_{\bbeta \in \R^{K+1}} \left\{ \bbeta^\T\ts + h_\calR(\tau - \bbeta^\T\tphi) \right\},
\end{equation}
and $w \in \calW_\calR$ attains $U_\calR$ exactly when $\E_S(wu^\star) = h_\calR(u^\star)$, where $u^\star = \tau - \bbeta^{\star\T}\tphi$ for any minimizer $\bbeta^\star$. The bound $L_\calR$ is obtained by applying \eqref{eq:gendual} to $-\tau$ and changing sign.
\end{enumerate}
\end{theorem}

Part (i) is noted by \citet{saha2026} for their classes, and part (ii) is standard convex duality \citep{rockafellar1970}. Its use here is that program \eqref{eq:gendual} has $K+1$ variables whatever the dimension and type of the covariates, and that a restriction enters only through $h_\calR$, which may itself be a program. With $\calR$ the bounded non-negative functions, $h_\calR(u)$ is zero when $u \le 0$ almost surely and infinite otherwise, and $\calC_\calR$ is a cone, denoted $\calC_S$.

\begin{assumption}[Interior summaries]
\label{ass:interior}
$\ts$ belongs to the interior of $\calC_S$.
\end{assumption}

This assumption fails in boundary cases, for example when the target reports a zero proportion in a category that the source contains.

\begin{proposition}[Unrestricted bounds]
\label{prop:unrestricted}
Under Assumptions~\ref{ass:regularity} and~\ref{ass:interior}, $U_\infty = \min\{\bbeta^\T\ts : \bbeta^\T\tphi \ge \tau \ P_S\text{-almost surely}\}$ and $L_\infty = \max\{\bbeta^\T\ts : \bbeta^\T\tphi \le \tau \ P_S\text{-almost surely}\}$, where the minimum of the empty set is $+\infty$ and the maximum is $-\infty$. Moreover, $\E_S(w\tau)$ takes the same value for every $w \in \calW$ if and only if $\sigma_\perp = 0$.
\end{proposition}

Geometrically, $U_\infty$ and $L_\infty$ are the heights, above $\bs_T$, of the upper and lower boundaries of the convex hull of $\{\bphi(\bx), \tau(\bx)\}$ as $\bx$ ranges over the support, the classical picture of a moment problem \citep{karlin1966}. Three properties make $\Theta_\infty$ unsuitable for decisions. It depends on $P_S$ only through its null sets. Its bounds are in general not attained, because a boundary point of the hull is the mean of a distribution on at most $K+1$ covariate profiles. Finally, in a sample they solve a linear program on the sample support, so standard inference does not apply.

Theorem~\ref{thm:identification}(i) is the reason every exact-balancing estimator is consistent when the conditional effect is linear in the reported features. The converse in Proposition~\ref{prop:unrestricted} needs the interior condition. If the target reports no patient in a category that the source contains, any $\tau$ that is constant outside it is identified. A quantitative statement requires a restriction that limits how far the target is from the source.

\section{Sharp Bounds Under an Effective-Sample-Size Floor}
\label{sec:bounds}

\subsection{The bounds}
The two trials recruit from the same disease population under broadly similar eligibility rules, so it is credible that the target is a reweighting of the source of moderate size. For weights $w_1, \ldots, w_n$ the ESS is $(\sum_i w_i)^2/\sum_i w_i^2$, and its ratio to $n$ converges to $1/\E_S(w^2)$. For a budget $\rho^2 \ge 0$ we therefore let
\begin{equation}
\label{eq:Wrho}
\calW_\rho = \left\{ w \in \calW : \E_S\{w(\bX)^2\} \le 1 + \rho^2 \right\}, \quad U_\rho = \sup_{w \in \calW_\rho}\E_S(w\tau), \quad L_\rho = \inf_{w \in \calW_\rho}\E_S(w\tau).
\end{equation}
The set $\calW_\rho$ contains every non-negative weighting of the source that reproduces $\bs_T$ and retains an ESS of at least $n/(1+\rho^2)$, and $\E_S(w^2) - 1$ is the $\chi^2$ divergence of the target from the source. We let $\rho_{\min}$ be the smallest budget for which $\calW_\rho$ is not empty, and define
\begin{equation}
\label{eq:delta}
w_\dagger(\bx) = \ts^\T\bM^{-1}\tphi(\bx), \qquad \Delta^2 = \ts^\T\bM^{-1}\ts - 1, \qquad c_T = \bbeta_\circ^\T\ts .
\end{equation}
Here $w_\dagger$ has the smallest norm among all functions, of either sign, that satisfy the balance constraints, $\Delta^2$ is the squared Mahalanobis distance between the target summaries and the source means of $\bphi$, and $c_T$ is the regression $\tau_\parallel$ evaluated at the target summaries.

\begin{theorem}[Sharp bounds under an ESS floor]
\label{thm:bounds}
Suppose Assumption~\ref{ass:regularity} holds.
\begin{enumerate}
\item[(i)] Every $w \in \calW$ with $\E_S(w^2) = 1 + \rho_w^2$ satisfies $\lvert\E_S(w\tau) - c_T\rvert \le (\rho_w^2 - \Delta^2)^{1/2}\sigma_\perp$. Consequently $\rho_{\min} \ge \Delta$, with equality if and only if $w_\dagger \ge 0$ almost surely, and for $\rho \ge \rho_{\min}$
\begin{equation}
\label{eq:closed}
c_T - (\rho^2 - \Delta^2)^{1/2}\sigma_\perp \;\le\; L_\rho \;\le\; U_\rho \;\le\; c_T + (\rho^2 - \Delta^2)^{1/2}\sigma_\perp .
\end{equation}
\item[(ii)] If $\sigma_\perp > 0$, the last inequality in \eqref{eq:closed} is an equality if and only if $w_\dagger + (\rho^2 - \Delta^2)^{1/2}\tau_\perp/\sigma_\perp \ge 0$ almost surely, and the first if and only if $w_\dagger - (\rho^2 - \Delta^2)^{1/2}\tau_\perp/\sigma_\perp \ge 0$ almost surely.
\item[(iii)] If Assumption~\ref{ass:interior} also holds and $\rho > \rho_{\min}$, then
\begin{equation}
\label{eq:dual}
U_\rho = \min_{\bbeta \in \R^{K+1}} \left\{ \bbeta^\T\ts + (1+\rho^2)^{1/2}\norm{(\tau - \bbeta^\T\tphi)_+} \right\},
\end{equation}
where $(u)_+ = \max(u, 0)$, and $L_\rho$ is obtained by applying \eqref{eq:dual} to $-\tau$ and changing sign. If a minimizer $\bbeta^\star$ has $\norm{(\tau - \bbeta^{\star\T}\tphi)_+} > 0$, the upper bound is attained by the unique density ratio
\begin{equation}
\label{eq:extremal}
w^\star_U = (1+\rho^2)^{1/2}\,(\tau - \bbeta^{\star\T}\tphi)_+ \big/ \norm{(\tau - \bbeta^{\star\T}\tphi)_+} ;
\end{equation}
otherwise the floor does not bind and $U_\rho = U_\infty$.
\end{enumerate}
\end{theorem}

Program \eqref{eq:dual} is \eqref{eq:gendual} for the restriction $\{w \ge 0 : \norm{w} \le (1+\rho^2)^{1/2}\}$, whose support function is $(1+\rho^2)^{1/2}\norm{u_+}$. The two density ratios $w^\star_L$ and $w^\star_U$ are the reconstructions that give the method its name. Each defines a target population that matches every published summary, respects the floor, and is the least or the most favorable for the estimand, and each can be inspected for clinical plausibility like MAIC weights.

\subsection{Geometry of the identified set}
\label{sec:geometry}
The bounds have a simple geometric description, in the space of weights and of moments.

\emph{Weights.} In $L_2(P_S)$ the balance constraints $\E_S(w\tphi) = \ts$ define an affine subspace. Its point nearest the origin is $w_\dagger$, at squared distance $1 + \Delta^2$, and the budget $\E_S(w^2) \le 1 + \rho^2$ is a ball about the origin. By Pythagoras' theorem the two intersect in a ball of radius $r = (\rho^2 - \Delta^2)^{1/2}$ about $w_\dagger$ within the subspace, and $\calW_\rho$ is the part of that ball inside the cone of non-negative functions. The transported effect $\ip{w}{\tau}$ is a linear function of $w$ that varies on the subspace only through $\tau_\perp$. Thus, the closed-form interval \eqref{eq:closed} is its range over the ball, and the sharp interval its range over the part of the ball inside the cone (Figure~S1).

\emph{Moments.} We let $\bZ = \{\bphi(\bX)^\T, \tau(\bX)\}^\T$, with mean $\bm{\mu}_Z$ and covariance matrix $\bSigma_Z$ under $P_S$, and for $\rho \ge 0$ define
\begin{align*}
\calA_\rho &= \left\{ \E_S(w\bZ) : w \ge 0,\ \E_S(w) = 1,\ \E_S(w^2) \le 1 + \rho^2 \right\}, \\
\calE_\rho &= \left\{ \bm{z} : (\bm{z} - \bm{\mu}_Z)^\T\bSigma_Z^{-1}(\bm{z} - \bm{\mu}_Z) \le \rho^2 \right\}.
\end{align*}
Thus, $\calA_\rho$ is the set of mean vectors of the reported features and the conditional effect over all populations within $\chi^2$ divergence $\rho^2$ of the source, and $\calE_\rho$ is a concentration ellipsoid of the source. We write $U_\rho(\bs)$ and $L_\rho(\bs)$ for the bounds when the published summaries are $\bs$.

\begin{proposition}[Geometry of the identified set]
\label{prop:geometry}
Suppose Assumption~\ref{ass:regularity} holds.
\begin{enumerate}
\item[(i)] $\calA_\rho$ is convex and compact, it increases with $\rho$ from the single point $\calA_0 = \{\bm{\mu}_Z\}$, and $[L_\rho, U_\rho] = \{\theta : (\bs_T^\T, \theta)^\T \in \calA_\rho\}$. Under Assumption~\ref{ass:interior} and for $\rho > \rho_{\min}$, this interval is a single point if and only if $\sigma_\perp = 0$.
\item[(ii)] If $\sigma_\perp > 0$, then $\calA_\rho \subseteq \calE_\rho$, with equality when $\norm{\bSigma_Z^{-1/2}(\bZ - \bm{\mu}_Z)} \le 1/\rho$ almost surely. For $\bm{z} = (\bm{m}^\T, \theta)^\T$,
\[
(\bm{z} - \bm{\mu}_Z)^\T\bSigma_Z^{-1}(\bm{z} - \bm{\mu}_Z) = \Delta^2(\bm{m}) + \{\theta - c(\bm{m})\}^2/\sigma_\perp^2 ,
\]
where $\Delta^2(\bm{m})$ is the squared Mahalanobis distance of $\bm{m}$ from $\E_S(\bphi)$ and $c(\bm{m}) = \bbeta_\circ^\T(1, \bm{m}^\T)^\T$.
\item[(iii)] The union of the sets $\calA_\rho$ contains the interior of the convex hull of the support of $\bZ$ and is contained in its closure. Under Assumption~\ref{ass:interior}, $U_\rho \uparrow U_\infty$ and $L_\rho \downarrow L_\infty$ as $\rho \to \infty$.
\item[(iv)] On the set of pairs $(\bs, \rho^2)$ for which $\calW_\rho$ is not empty, $U_\rho(\bs)$ is concave and $L_\rho(\bs)$ is convex, jointly in the two arguments. Both are therefore continuous in the interior of that set, and under the conditions of Theorem~\ref{thm:bounds}(iii) every minimizer $\bbeta^\star$ of \eqref{eq:dual} satisfies $U_\rho(\bs') \le U_\rho(\bs_T) + \sum_{k=1}^K \beta^\star_k(s'_k - s_{T,k})$ for all $\bs'$.
\end{enumerate}
\end{proposition}

\begin{figure}[t]
\centering
\includegraphics[width=0.97\textwidth]{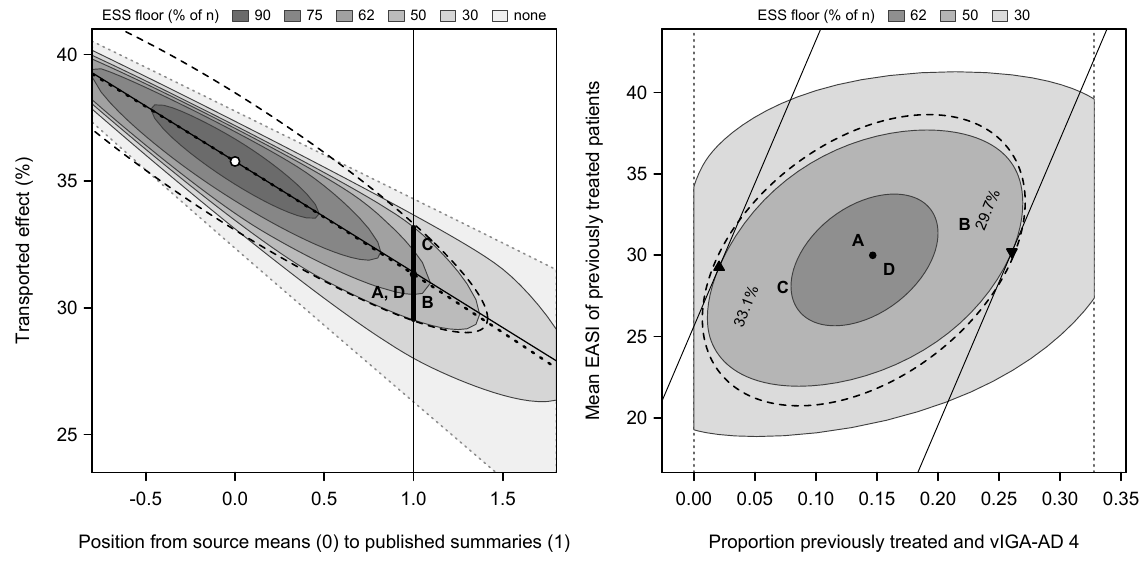}
\caption{Geometry of the identified set in the synthetic design of Section~\ref{sec:numerical}. The left panel shows a section of the sets $\calA_\rho$ along the line from the source means of the reported features (0) to the published summaries (1), for six ESS floors. The dashed curve is the ellipsoid for the $50\%$ floor, the straight line is the regression plane and the dotted curve is MAIC. The thick segment is the identified interval at the $50\%$ floor, and A to D are four targets with the published summaries. The right panel shows the target values of two unreported summaries that are compatible with the reported ones, for three floors, with the ellipse for the $50\%$ floor (dashed) and the logical limits of the proportion (dotted). The triangles are the two extremal reconstructions at the $50\%$ floor under a working model with these two terms, where lines of constant effect touch the set.}
\label{fig:geometry}
\end{figure}

Part (ii) is a multivariate form of the inequality behind the Chapman--Robbins bound, that a reweighting of $\chi^2$ divergence $\rho^2$ cannot move the mean of any function by more than $\rho$ of its standard deviations. The published summaries fix the first $K$ coordinates of the mean vector, and the identified interval is what remains free in the last one, the chord of $\calA_\rho$ above $\bs_T$ (Figure~\ref{fig:geometry}, left). Correspondingly, the closed form \eqref{eq:closed} is the chord of the ellipsoid. Its midpoint lies on the regression plane, the classical property that a regression line bisects the vertical chords of a concentration ellipse, and its half-length is $(\rho^2 - \Delta^2)^{1/2}\sigma_\perp$.

The picture separates three quantities that current practice does not distinguish. The first is $\Delta^2$, the divergence that the summaries force. The ellipsoid reaches the vertical line above $\bs_T$ only when $\rho \ge \Delta$, so no weighting that matches the summaries can have an ESS fraction above $1/(1+\Delta^2)$, a bound available before any weights are computed. The second is $\rho^2 - \Delta^2$, the divergence that the summaries do not account for. The third is $\sigma_\perp$, the thickness of the ellipsoid in the direction of the effect, a property of the outcome and not of the populations. An anchored comparison is thereby exposed to the non-linearity of the effect, and an unanchored one to that of the whole prognostic function.

Existing estimators are points in this picture. Every weighting that reproduces the summaries lies on the chord of $\calA_\rho$ at its own ESS, in particular MAIC and the ESS-maximizing weights of \citet{jackson2021}. The center $c_T$ is what a regression-based comparison with identity link reports, and it is also the estimate from the minimum-variance calibration weights $w_\dagger$. Note that it can lie outside the sharp interval when $w_\dagger$ takes negative values. With $\rho = \rho_{\mathrm{M}}$, the budget of the MAIC weights, the interval contains what could have been reported by any analyst whose weights match the summaries at least as efficiently as MAIC.

By part (iv) the bounds are continuous in the summaries, with slopes given by the dual solution, so the effect of rounding or sampling error can be read from $\bbeta^\star$ (Section~S3.4).

\emph{Several estimands.} The means over $\calW_\rho$ of a vector of functions form a convex and compact set inside an ellipsoid (Proposition~S4). For unreported features this describes what the summaries imply about them (Figure~\ref{fig:geometry}, right), and for the two arm-specific regressions it gives the identified set of a risk ratio or an odds ratio (Section~S3.3).

\subsection{Other restrictions: dispersion and smoothness}
\label{sec:family}
The ESS floor limits the dispersion of the density ratio. \citet{saha2026} limit its roughness, and three of their four classes of densities are convex, so that Theorem~\ref{thm:identification} applies to them (Section~S2.3). One of the three, defined by a norm in a reproducing kernel Hilbert space, belongs to one family with the ESS floor. We let $\Omega$ be a bounded self-adjoint operator on $L_2(P_S)$ with $\ip{u}{\Omega u} > 0$ for $u \ne 0$, write $\ip{u}{v}_\Omega = \ip{u}{\Omega v}$ and $\norm{u}_\Omega = \ip{u}{u}_\Omega^{1/2}$, and for $\ell \ge 0$ let $\calR_{\Omega,\ell}$ be the set of functions $w \ge 0$ of the form $w = 1 + \Omega^{1/2}v$ with $\norm{v} \le \ell$. With $\Omega$ the identity we have $\calW \cap \calR_{\Omega,\rho} = \calW_\rho$, because $\E_S(w) = 1$ on $\calW$. With $\Omega$ the integral operator of the Gaussian kernel $k$, $(\Omega u)(\bx) = \E_S\{k(\bx, \bX)u(\bX)\}$, the set $\calW \cap \calR_{\Omega,\ell}$ is their class, in which $w - 1$ has norm at most $\ell$ in the Hilbert space of $k$.

\begin{proposition}[Ellipsoidal restrictions]
\label{prop:ellipsoid}
Suppose Assumption~\ref{ass:regularity} holds. Let $\bm{b}_\Omega$ and $e_\Omega$ be the coefficients and the residual of the regression of $\tau$ on $\tphi$ in the inner product $\ip{\cdot}{\cdot}_\Omega$, and let $\bm{G}_\Omega = \E_S\{\tphi(\Omega\tphi)^\T\}$, $\bm{d} = \ts - \E_S(\tphi)$, $\Delta_\Omega^2 = \bm{d}^\T\bm{G}_\Omega^{-1}\bm{d}$ and $c_\Omega = \bm{b}_\Omega^\T\ts + \E_S(e_\Omega)$. The set $\calW \cap \calR_{\Omega,\ell}$ is empty when $\ell < \Delta_\Omega$, and every $w$ in it satisfies
\begin{equation}
\label{eq:Qclosed}
\left\lvert \E_S(w\tau) - c_\Omega \right\rvert \le (\ell^2 - \Delta_\Omega^2)^{1/2}\norm{e_\Omega}_\Omega .
\end{equation}
If $\norm{e_\Omega}_\Omega > 0$ and $\ell \ge \Delta_\Omega$, the limit with sign $\pm$ is attained exactly when $1 + (\Omega\tphi)^\T\bm{G}_\Omega^{-1}\bm{d} \pm (\ell^2 - \Delta_\Omega^2)^{1/2}\Omega e_\Omega/\norm{e_\Omega}_\Omega \ge 0$ almost surely. With $\Omega$ the identity and $\ell = \rho$, \eqref{eq:Qclosed} is \eqref{eq:closed} and this condition is that of Theorem~\ref{thm:bounds}(ii).
\end{proposition}

Thus, a restriction on smoothness replaces least squares by a regression in the metric of the kernel and leaves the structure of the bounds unchanged. Corollary~\ref{cor:breakdown} and Theorem~\ref{thm:value} carry over in the same way (Section~S2.3). Theorem~\ref{thm:identification} also covers budgets on an $f$-divergence and bands around a reference weighting (Section~S2).

\section{Tools for Decisions}
\label{sec:tools}

\subsection{Choosing the floor and the breakdown point}
The floor is a sensitivity parameter. The data of one comparison do not identify it, and we do not claim that the truth lies in $\calW_\rho$ for a known $\rho$. A floor has to lie below $1/(1+\Delta^2)$, the largest ESS fraction that the summaries allow, so we state it relative to that value. Note that the ESS of the MAIC weights measures the divergence of one compatible target and is not evidence that the true target is as close. Completed trials can inform the choice. If a working model with regressors $\bb$ holds (Section~\ref{sec:inference}), the union interval is valid whenever the budget is at least $\Delta^2(\bb)$, the squared Mahalanobis distance computed with all regressors, whatever else differs in the target (Proposition~S18). For pairs of completed trials with IPD this distance can be estimated without outcome data, and its excess over $\Delta^2$ gives a relative floor that can be fixed in advance for a new comparison that resembles these pairs (Section~S9). We recommend reporting the bounds as a function of the ESS floor and, for a decision, the floor at which the conclusion fails.

\begin{corollary}[Breakdown point]
\label{cor:breakdown}
Let $t$ be a decision threshold with $t < c_T$ and $t < L_{\rho_{\min}}$, and suppose $\sigma_\perp > 0$. The statement $\theta_T > t$ holds for every target in $\calW_\rho$ if and only if $L_\rho > t$, and $\rho_\star(t) = \sup\{\rho : L_\rho > t\}$ satisfies $\rho_\star(t)^2 \ge \Delta^2 + \{(c_T - t)/\sigma_\perp\}^2$, with equality when the first inequality in \eqref{eq:closed} is an equality at $\rho = \rho_\star(t)$.
\end{corollary}

By Proposition~\ref{prop:geometry}(ii) the right-hand side is the squared Mahalanobis distance from the source mean of $\bZ$ to the point $(\bs_T, t)$ where the conclusion fails. The conclusion can be overturned only by a target against which the source trial has an ESS fraction below $1/\{1+\rho_\star(t)^2\}$. This plays the role of the breakdown frontier of \citet{masten2020} and the robustness value of \citet{cinelli2020}, on a scale MAIC users already report.

\subsection{The value of an additional summary}
Assume the analyst can ask for one more summary, the target mean $\gamma = \E_T\{g(\bX)\}$ of a feature $g \in L_2(P_S)$ that is not affine in $\bphi$, for example one cell of a cross-tabulation. The value $\gamma$ is unknown when the request is made, so the choice of request should not depend on it. We let $g_\perp$ be the residual of $g$ after least-squares regression on $\tphi$, $\sigma_g = \norm{g_\perp}$, $\gamma_\dagger = \E_S(w_\dagger g)$, and
\begin{equation}
\label{eq:partial}
R_g = \ip{g_\perp}{\tau_\perp}/(\sigma_g\sigma_\perp), \qquad b_g = \ip{g_\perp}{\tau_\perp}/\sigma_g^2,
\end{equation}
the partial correlation and regression coefficient of $\tau$ on $g$ given the reported features. We let $L_\rho(\gamma)$ and $U_\rho(\gamma)$ be the bounds with the constraint $\E_S(wg) = \gamma$ added to $\calW_\rho$.

\begin{theorem}[Value of an additional summary]
\label{thm:value}
Suppose Assumption~\ref{ass:regularity} holds and $\sigma_\perp > 0$.
\begin{enumerate}
\item[(i)] On the interval of attainable values of $\gamma$, $U_\rho(\gamma)$ is concave and $L_\rho(\gamma)$ is convex, with $\max_\gamma U_\rho(\gamma) = U_\rho$ and $\min_\gamma L_\rho(\gamma) = L_\rho$.
\item[(ii)] For every attainable $\gamma$, both $L_\rho(\gamma)$ and $U_\rho(\gamma)$ lie in the interval
\begin{equation}
\label{eq:value}
c_T + b_g(\gamma - \gamma_\dagger) \;\pm\; \left\{\rho^2 - \Delta^2 - (\gamma - \gamma_\dagger)^2/\sigma_g^2\right\}^{1/2}\sigma_\perp\left(1 - R_g^2\right)^{1/2},
\end{equation}
and they equal its endpoints when the corresponding extremal weights are non-negative.
\item[(iii)] The width of \eqref{eq:value} is at most $(1 - R_g^2)^{1/2}$ times the width of \eqref{eq:closed}, with equality at $\gamma = \gamma_\dagger$. For a vector of additional summaries the factor is $(1 - R^2)^{1/2}$, with $R^2$ the multiple partial $R^2$ of $\tau$ on the additional features given the reported ones.
\end{enumerate}
\end{theorem}

In the space of weights the new summary cuts the ball of radius $r$ by a hyperplane, and $R_g$ is the cosine of the angle between $g_\perp$ and $\tau_\perp$. Whatever value is disclosed, the closed-form interval shrinks by at least the factor $(1 - R_g^2)^{1/2}$, so the most valuable request is the candidate with the largest squared partial correlation with the conditional effect. For the sharp interval, however, the factor is only a guide. Ranking candidates by $R_g^2$ is the same as ranking them by the absolute value of $R_g\sigma_\perp = \ip{g_\perp}{\tau}/\sigma_g$, a linear functional of $\tau$. It is estimated at the $n^{-1/2}$ rate by regressing the outcome on $\tphi$ and $g$ in each arm and taking the difference between the two coefficients of $g$, multiplied by $\sigma_g$.

\subsection{Published outcomes, censoring and several comparator trials}
\label{sec:outcomes}
In an anchored comparison the target trial also publishes an outcome, the response $\mu_0$ of the control arm that it shares with the source trial. If the control regression $m_0(\bx) = \E_S(Y \mid \bX = \bx, A = 0)$ holds in the target as well, then $\E_S(wm_0) = \mu_0$. Thus, $\mu_0$ is a further summary, whose feature the source trial estimates, and Theorem~\ref{thm:value} applies with $g = m_0$ and $\gamma = \mu_0$. Two consequences follow (Proposition~S15). First, no weighting that reproduces the summaries and the control response has an ESS fraction above $1/(1 + \Delta^2 + z_0^2)$, where $z_0 = (\mu_0 - \gamma_\dagger)/\sigma_g$ is the standardized distance of the control response from its regression prediction. Under this assumption a published outcome can thereby refute a floor that the covariate summaries allow. Second, the closed-form interval is recentered and shortened by at least the factor $(1 - R_g^2)^{1/2}$, and the union interval of Section~\ref{sec:inference}, restricted to the targets that pass a test of the control response, is valid uniformly when the working model also holds for the control regression. In the design of Section~\ref{sec:numerical} the gain is small, because the partial correlation of prognosis and effect is small there. For time-to-event outcomes, restricted mean survival times and survival probabilities are means. With Kaplan--Meier weights for censoring that is independent of the event time and the covariates within each arm, the union interval remains valid for each fixed distribution, and standard errors that ignore the estimation of the censoring distribution are too large (Proposition~S16). When the comparator has several trials, the bounds for a weighted average of their populations are the averages of the trial-specific bounds. At the same average budget they are never wider than the bounds for the pooled summaries, because the dispersion of the summaries between the trials is divergence that the separate summaries account for (Proposition~S17).

\section{Estimation and Inference}
\label{sec:inference}

\subsection{Estimators}
We replace expectations over $P_S$ by sample means, written $\Pn$. The conditional effect is unknown, but randomization supplies an unbiased signal for it. For any fixed functions $m_0$ and $m_1$, the pseudo-outcome
\begin{equation}
\label{eq:pseudo}
\xi = m_1(\bX) - m_0(\bX) + A\{Y - m_1(\bX)\}/\pi - (1-A)\{Y - m_0(\bX)\}/(1-\pi)
\end{equation}
satisfies $\E_S(\xi \mid \bX) = \tau(\bX)$. Every linear functional of $\tau$, including the center $c_T$, is therefore estimable at the $n^{-1/2}$ rate without a model. The quantity that governs the width, $\sigma_\perp$, is however a quadratic functional and requires an estimate of $\tau$ itself.

\emph{Plug-in estimator under a working model.} We fix in advance a vector of regressors $\bb = (\tphi^\T, \bpsi^\T)^\T$, in which the $q$ components of $\bpsi$ are candidate effect-modifier terms that are not affine in $\bphi$, for example interactions, squares and indicators of joint categories. We let $\hat\bvartheta = \hat\bvartheta_1 - \hat\bvartheta_0$ denote the difference between the arm-specific least-squares coefficients of $Y$ on $\bb(\bX)$. Under randomization $\hat\bvartheta$ estimates the coefficient $\bvartheta = (\bvartheta_\phi^\T, \bvartheta_\psi^\T)^\T$ of the $L_2(P_S)$ projection $\tau_b = \bvartheta^\T\bb$ of $\tau$ on the span of the regressors, whether or not the projection is the truth. The plug-in bounds $\hat L_\rho$ and $\hat U_\rho$ solve \eqref{eq:dual} with $\Pn$ for $\E_S$ and $\hat\tau_b = \hat\bvartheta^\T\bb$ for $\tau$, and the closed-form bounds $\hat c_T \pm (\rho^2 - \hat\Delta^2)^{1/2}\hat\sigma_\perp$ are the sample version of \eqref{eq:closed}. Under the working model a target enters only through its means of the candidate terms, since for every $w \in \calW$,
\begin{equation}
\label{eq:linear_gamma}
\E_S(w\tau_b) = \bvartheta_\phi^\T\ts + \bvartheta_\psi^\T\bgamma_w, \qquad \bgamma_w = \E_S(w\bpsi) = \E_T\{\bpsi(\bX)\}.
\end{equation}
As $\tau - \tau_b$ is orthogonal to the reported features, Theorem~\ref{thm:bounds}(i) gives
\begin{equation}
\label{eq:sieve}
\lvert U_\rho(\tau) - U_\rho(\tau_b)\rvert \le (\rho^2 - \Delta^2)^{1/2}\norm{\tau - \tau_b},
\end{equation}
and the same for the lower bound, where $U_\rho(\cdot)$ is the bound for the function in parentheses. A working model that omits an effect modifier understates the width by at most this amount.

\emph{Doubly robust estimator.} We split the sample into $J$ folds. For fold $j$ we estimate $\tau$ and the arm-specific regressions by any method from the other folds, which gives $\hat\tau_j$ and pseudo-outcomes $\hat\xi_j$. Thereafter we compute the extremal weights $\hat w_{U,j}$ of \eqref{eq:extremal} from $\hat\tau_j$ and the covariates of all participants. Finally, we let $\hat U_j$ be the plug-in value $\Pn(\hat w_{U,j}\hat\tau_j)$ plus the mean of $\hat w_{U,j}(\hat\xi_j - \hat\tau_j)$ over fold $j$. The estimator is $\hat U^{\mathrm{dr}}_\rho = J^{-1}\sum_j \hat U_j$, and $\hat L^{\mathrm{dr}}_\rho$ is defined in the same way.

\subsection{Efficient estimation of the bounds}
\begin{assumption}[Regular extremal population]
\label{ass:regular}
$\rho > \rho_{\min}$; program \eqref{eq:dual} has a minimizer $\bbeta^\star$ with $\norm{(\tau - \bbeta^{\star\T}\tphi)_+} > 0$ and $P_S\{\tau(\bX) = \bbeta^{\star\T}\tphi(\bX)\} = 0$; and $1, \phi_1, \ldots, \phi_K$ are linearly independent on $\{w^\star_U > 0\}$, where $\tau$ is not affine in $\bphi$. The same holds for the lower bound.
\end{assumption}

Under this assumption the minimizer is unique, see Lemma~S10. When the extremal weights of Theorem~\ref{thm:bounds}(ii) are positive almost surely, the assumption reduces to $\sigma_\perp > 0$ and $\rho > \Delta$. It fails when the floor does not bind.

\begin{theorem}[Efficiency]
\label{thm:efficient}
Let Assumptions~\ref{ass:regularity}, \ref{ass:interior} and~\ref{ass:regular} hold, $Y$ be bounded and $\E_S\norm{\tphi}^4 < \infty$.
\begin{enumerate}
\item[(i)] $U_\rho$ is a pathwise differentiable functional of $P_S$, with efficient influence function
\begin{equation}
\label{eq:eif}
\mathrm{IF}_U = w^\star_U(\bX)\{\xi - \tau(\bX)\} + \tfrac{1}{2}\left[ w^\star_U(\bX)\{\tau(\bX) - \bbeta^{\star\T}\tphi(\bX)\} - (U_\rho - \bbeta^{\star\T}\ts) \right],
\end{equation}
where $\xi$ is \eqref{eq:pseudo} with $m_a(\bx) = \E_S(Y \mid \bX = \bx, A = a)$.
\item[(ii)] Suppose the $\hat\tau_j$ and the estimated regressions of both arms are uniformly bounded, $\norm{\hat\tau_j - \tau} = o_P(n^{-1/4})$, the estimated regressions converge in $L_2(P_S)$ to limits $\bar m_0$ and $\bar m_1$, and either $\tphi$ is bounded and the $\hat\tau_j$ belong to a fixed Donsker class, or the weights of fold $j$ are computed from the covariates of fold $j$ alone. Then $n^{1/2}(\hat U^{\mathrm{dr}}_\rho - U_\rho)$ converges in distribution to a centered normal variable whose variance is that of \eqref{eq:eif} with $m_a = \bar m_a$. The variance attains the semiparametric efficiency bound when $\bar m_a$ is the true regression.
\item[(iii)] Suppose instead that, under the other conditions of (ii), $\hat\tau_j$ converges in $L_2(P_S)$ to a function $\bar\tau \ne \tau$ for which Assumption~\ref{ass:regular} holds. Then $\hat U^{\mathrm{dr}}_\rho$ converges in probability to $\E_S(\bar w_U\tau)$, where $\bar w_U \in \calW_\rho$ is the extremal density ratio for $\bar\tau$. This limit lies in $[L_\rho, U_\rho]$.
\end{enumerate}
The same statements hold for the lower bound.
\end{theorem}

The first term of \eqref{eq:eif} is the uncertainty about the conditional effect, weighted as in the extremal population, and the second is the uncertainty about the source covariate distribution, which enters both the feasible set and the objective. Part (ii) says that the efficient estimator of each bound is the doubly robust estimate of the average effect in its reconstructed population. By part (iii), with a wrong model for $\tau$ the estimated interval can be too short, but each endpoint still converges to the effect in a population that matches the summaries and respects the floor. In trials of the usual size, however, the rate condition is out of reach for a flexible learner, and noise in $\hat\tau_j$ shortens the doubly robust interval (Section~S5.8).

\subsection{Confidence intervals}
The plug-in bounds are asymptotically normal under Assumption~\ref{ass:regular} (Proposition~S11), with standard errors $\widehat{\mathrm{se}}_L$ and $\widehat{\mathrm{se}}_U$ obtained from their influence functions. However, the assumption fails where it matters most. When $\sigma_\perp = 0$ the estimand is point identified, $\hat U_\rho - \hat c_T$ behaves like the norm of a Gaussian vector, the plug-in width is biased upward because noise in $\hat\bvartheta$ is indistinguishable from non-linearity, and no regular estimator of the bounds exists \citep{hirano2012}. We therefore need an interval whose validity does not depend on whether the effect is linear in the reported features.

To construct one, we note that the difficulty lies in the supremum over targets and not in any single target. By \eqref{eq:linear_gamma} and the ellipsoid of Section~\ref{sec:bounds}, the transported effect in a fixed target $w \in \calW_\rho$ is
\begin{equation}
\label{eq:theta_u}
\E_S(w\tau_b) = c_T + (\rho^2 - \Delta^2)^{1/2}\,\bu^\T\bfeta, \qquad \bfeta = \bSigma_\psi^{1/2}\bvartheta_\psi ,
\end{equation}
where $\bSigma_\psi$ is the covariance matrix of the residual of $\bpsi$ after regression on $\tphi$, and $\bu$ is a vector in the unit ball of $\R^q$ that indexes the target. For each fixed $\bu$ the right-hand side is a smooth function of moments. We estimate it by $\hat\theta(\bu) = \hat c_T + (\rho^2 - \hat\Delta^2)^{1/2}\bu^\T\hat{\bfeta}$, with a standard error $\widehat{\mathrm{se}}(\bu)$ given in the supplement. Letting $z = \Phi^{-1}(1 - \alpha/2)$, we define
\begin{equation}
\label{eq:ci}
\mathrm{CI}_{\cup} = \bigcup_{\norm{\bu} \le 1} \left[\hat\theta(\bu) - z\,\widehat{\mathrm{se}}(\bu),\ \hat\theta(\bu) + z\,\widehat{\mathrm{se}}(\bu)\right], \qquad
\mathrm{CI}_{\mathrm{W}} = \left[\hat L_\rho - z\,\widehat{\mathrm{se}}_L,\ \hat U_\rho + z\,\widehat{\mathrm{se}}_U\right].
\end{equation}
The first is the union of ordinary Wald intervals over all targets that the closed-form bounds allow, an uncertainty region in the sense of \citet{vansteelandt2006}. The second is the Wald interval for the sharp bounds.

A third interval needs no floor. Assume it is known that the target means of the candidate terms lie in a polytope $\calM_0$ with vertices $\bgamma_1, \ldots, \bgamma_J$. The leading example is a single candidate term that is the indicator of a joint category of two reported binary features, with published proportions $p_1$ and $p_2$. Every target that matches the summaries then has a joint proportion between the Fr\'echet limits $\max(0, p_1 + p_2 - 1)$ and $\min(p_1, p_2)$. By \eqref{eq:linear_gamma} the effect in a target with $\bgamma_w = \bgamma$ is the fixed linear combination $(\ts^\T, \bgamma^\T)\bvartheta$ of regression coefficients, with estimate $\hat\theta_0(\bgamma)$ and standard error $\widehat{\mathrm{se}}_0(\bgamma)$ from the usual sandwich formula. We define
\begin{equation}
\label{eq:ci0}
\mathrm{CI}_0 = \Big[\min_{j}\big\{\hat\theta_0(\bgamma_j) - z\,\widehat{\mathrm{se}}_0(\bgamma_j)\big\},\ \max_{j}\big\{\hat\theta_0(\bgamma_j) + z\,\widehat{\mathrm{se}}_0(\bgamma_j)\big\}\Big],
\end{equation}
which is the union of the Wald intervals over the polytope, since the upper limit is convex in $\bgamma$ and the lower limit is concave.

\begin{theorem}[Confidence intervals]
\label{thm:ci}
Let $\bb$ be a working model and $\calP$ a set of distributions $P_S$ that satisfy Assumption~\ref{ass:regularity} and, for some $C < \infty$: $\norm{\bb(\bX)} \le C$, $\lvert Y\rvert \le C$ and $\Var_S(Y \mid \bX, A) \ge 1/C$ almost surely, and the smallest eigenvalue of $\E_S(\bb\bb^\T)$ is at least $1/C$.
\begin{enumerate}
\item[(i)] If $\rho^2 - \Delta^2 \ge 1/C$ for every $P_S \in \calP$, then
\[
\liminf_{n \to \infty}\ \inf_{P_S \in \calP}\ \inf_{w \in \calW_\rho} P\{\E_S(w\tau_b) \in \mathrm{CI}_{\cup}\} \ge 1 - \alpha .
\]
\item[(ii)] With no floor, $\liminf_{n}\,\inf_{P_S \in \calP}\,\inf\{P\{\E_S(w\tau_b) \in \mathrm{CI}_0\} : w \in \calW,\ \bgamma_w \in \calM_0\} \ge 1 - \alpha$.
\item[(iii)] Fix $P_S \in \calP$ that satisfies Assumption~\ref{ass:interior}, and $\rho > \rho_{\min}$. If Assumption~\ref{ass:regular} holds for $\tau_b$, or if $\tau_b$ is affine in $\bphi$ and the moment condition (S17) of the supplement holds, then $\liminf_n P\{\E_S(w\tau_b) \in \mathrm{CI}_{\mathrm{W}}\} \ge 1 - \alpha$ for every $w \in \calW_\rho$.
\end{enumerate}
\end{theorem}

Parts (i) and (ii) place no restriction on $\sigma_\perp$, so the intervals are valid uniformly whether the effect is point identified, weakly non-linear or strongly non-linear. Part (iii) covers only the two cases that pointwise asymptotics can treat and gives no guarantee between them. When the non-linear part of the effect is of the order of its standard error, the data pick the wrong extremal target with substantial probability, and if the two extremal targets have different standard errors $\mathrm{CI}_{\mathrm{W}}$ is too short on one side. In a design with unequal outcome variances its coverage falls to $\locWaldMin\%$, whereas that of $\mathrm{CI}_\cup$ is at least $\locUnionMin\%$ (Section~S5.6). We therefore use $\mathrm{CI}_\cup$ as the primary interval, and $\mathrm{CI}_0$ when logical limits are available and a floor is not wanted or is low. As $\mathrm{CI}_{\mathrm{W}}$ is shorter when the sharp bounds are much narrower than the closed form, we report it as a secondary analysis.

The intervals cover the whole identified set, so they are conservative for a single target when the set is wide. Moreover, $\mathrm{CI}_\cup$ is conservative near point identification, because the noisy vector $\hat{\bfeta}$ is longer on average than $\bfeta$. The excess grows with the number $q$ of candidate terms, which is the reason to keep the working model small. In Section~S5.7 we discuss sampling error in the published summaries, data-dependent floors and the bootstrap.

\section{Numerical Illustration and Simulation Study}
\label{sec:numerical}

\subsection{A synthetic design}
All data in this section are synthetic, with a design patterned loosely on a program in moderate-to-severe atopic dermatitis. The source population has six baseline covariates with a Gaussian-copula dependence structure: age, sex, the Eczema Area and Severity Index (EASI), affected body surface area (BSA), prior advanced systemic therapy, and a validated Investigator Global Assessment (vIGA-AD) score of 4. The outcome is EASI-75 response, with logistic models for the two arms. The effect on the logit scale decreases with prior therapy, with severity, and sharply for patients who are both previously treated and severe. The target is described by $K = 8$ summaries: means of all six covariates and the standard deviations of age and EASI (Table~S5). We compute population quantities on $\geoNoFloorN$ draws.

The summaries give $\Delta^2 = \idDeltaSq$, so no weighting that matches them can retain more than $\idEssBound\%$ of the source sample. With non-negative weights the maximum is $\idEssMax\%$, and MAIC retains $\idEssMaic\%$. A linear function of the reported features explains $\idRsqLin\%$ of the variance of the conditional effect, which leaves $\sigma_\perp = \idSigmaPerp$ percentage points. The regression center is $c_T = \idCenter\%$ and MAIC gives $\idMaic\%$. Figure~\ref{fig:geometry} shows the geometry and Figure~S2 the bounds along the ESS floor. Over all weightings at least as efficient as MAIC the effect ranges from $\idMaicL\%$ to $\idMaicU\%$. At a floor of $50\%$ of $n$ it ranges from $\idHalfL\%$ to $\idHalfU\%$, and the two extremal reconstructions give zero weight to $\idZeroMin\%$ and $\idZeroMax\%$ of the source. With no floor the bounds are $[\geoNoFloorL\%,\ \geoNoFloorU\%]$, approached by distributions on $\geoNoFloorAtoms = K+1$ profiles.

To check that the bounds contain what they should, we construct four target populations that share the published summaries exactly but differ in dependence structure. Target A is the exponential tilt, for which MAIC is correct by construction. Targets B and C add a positive and a negative association between prior therapy and severity, and target D makes previously treated patients more dispersed in age. Their effects are $\idThetaA\%$, $\idThetaB\%$, $\idThetaC\%$ and $\idThetaD\%$, each inside the sharp interval at the corresponding ESS, whereas MAIC returns $\idMaic\%$ for all four. The unreported proportion of target patients who are both previously treated and vIGA-AD 4 cannot be below 0 or above $\geoFrechetHi$ in any target with the published margins, and under a working model with that single interaction these logical limits bound the effect between $\geoLogicL\%$ and $\geoLogicU\%$ with no floor. If a competitor's reported effect is $30\%$, the conclusion that the transported effect exceeds it holds for every compatible target only while the floor is above $\idBreakEss\%$ of $n$. Among six candidate additional summaries, that proportion has a squared partial correlation of $\idValRsq$ with the conditional effect, whereas the other five have values below $\idValRsqOther$ (Section~S6).

\subsection{Sampling experiment}
We draw $\simReps$ source trials of each of five sizes from the synthetic population, randomized $1{:}1$, and analyze each at a floor of $50\%$ of $n$. We consider four scenarios. In three of them the active-arm response probability is $p_0(\bx) + \tau_{\mathrm{lin}}(\bx) + \lambda\tau_\perp(\bx)$, where $p_0$ is the control probability, $\tau_{\mathrm{lin}}$ is linear in three reported features and $\tau_\perp$ is the non-linear component of the design above. For $\lambda = 0$ the effect is point identified at $\simCenter\%$, for $\lambda = 1$ the identified interval is that of the design above, and $\lambda = 2$ doubles its half-width. The fourth scenario is the logistic design itself. For BDR we use working models with one candidate term, the interaction of prior therapy with vIGA-AD 4 ($q = 1$), with five prespecified interaction and quadratic terms ($q = 5$) and, as a check, with two terms that leave that interaction out. We assess the coverage for targets A to D and for the two extremal targets, in which the effect equals $L_\rho$ and $U_\rho$. As a benchmark for length we compute an oracle interval, the Wald interval that an analyst who knew the two extremal targets could report for the range between them.

\begin{table}[t]
\centering
\caption{Sampling experiment: coverage (\%) of nominal $95\%$ intervals and mean length in percentage points. ``A'' is target A and ``Ext.'' is the less well covered of the two extremal targets. $\mathrm{CI}_\cup$ is computed at an ESS floor of $50\%$ of $n$ under working models with $q$ candidate terms, $\mathrm{CI}_0$ uses no floor, and the oracle knows the two extremal targets. Scenarios 0, 1, 2 are the values of $\lambda$. The results are based on $\simReps$ replications.}
\label{tab:sim}
\small
\setlength{\tabcolsep}{4.2pt}
\begin{tabular}{@{}lrcccccccccc@{}}
\toprule
 & & \multicolumn{3}{c}{MAIC} & \multicolumn{2}{c}{$\mathrm{CI}_\cup$, $q = 1$} & \multicolumn{2}{c}{$\mathrm{CI}_\cup$, $q = 5$} & \multicolumn{2}{c}{$\mathrm{CI}_0$, $q = 1$} & Oracle \\
\cmidrule(lr){3-5}\cmidrule(lr){6-7}\cmidrule(lr){8-9}\cmidrule(lr){10-11}\cmidrule(l){12-12}
Scenario & $n$ & A & Ext. & Length & Ext. & Length & Ext. & Length & Ext. & Length & Length \\
\midrule
0 & $250$ & 92.7 & 92.7 & 26.0 & 97.9 & 35.3 & 99.8 & 46.5 & 99.1 & 40.1 & 26.0 \\
 & $1{,}000$ & 94.2 & 94.2 & 13.5 & 98.9 & 17.8 & 99.8 & 23.1 & 99.4 & 19.7 & 13.2 \\
 & $4{,}000$ & 94.5 & 94.5 & 6.8 & 99.0 & 8.9 & 99.8 & 11.5 & 99.4 & 9.8 & 6.7 \\[3pt]
1 & $250$ & 93.0 & 91.8 & 26.0 & 97.7 & 35.6 & 99.6 & 46.5 & 98.6 & 40.3 & 33.3 \\
 & $1{,}000$ & 94.3 & 90.9 & 13.5 & 98.0 & 18.7 & 99.7 & 23.5 & 98.7 & 20.7 & 18.6 \\
 & $4{,}000$ & 94.5 & 81.5 & 6.8 & 97.0 & 10.7 & 99.2 & 12.7 & 97.5 & 11.9 & 11.2 \\[3pt]
2 & $250$ & 92.7 & 88.1 & 25.9 & 96.9 & 36.8 & 99.2 & 47.1 & 98.5 & 41.7 & 36.7 \\
 & $1{,}000$ & 93.9 & 79.8 & 13.5 & 96.4 & 21.3 & 99.2 & 25.3 & 97.6 & 23.9 & 22.3 \\
 & $4{,}000$ & 94.7 & 42.5 & 6.8 & 94.7 & 13.8 & 98.2 & 15.4 & 97.2 & 15.9 & 14.9 \\[3pt]
Logistic & $250$ & 92.3 & 90.8 & 25.6 & 97.3 & 34.3 & 99.4 & 45.2 & 98.6 & 38.4 & 32.5 \\
 & $1{,}000$ & 94.2 & 90.7 & 13.3 & 97.8 & 18.0 & 99.6 & 22.8 & 98.3 & 19.8 & 18.2 \\
 & $4{,}000$ & 94.8 & 80.7 & 6.7 & 96.7 & 10.3 & 99.2 & 12.3 & 97.6 & 11.5 & 11.0 \\
\bottomrule
\end{tabular}
\end{table}

Table~\ref{tab:sim} shows the results for three sizes, and Section~S6.4 the rest. For the target that MAIC assumes, the MAIC interval covers in $\simMaicAMin$ to $\simMaicAMax\%$ of samples. For other targets with the same summaries, however, its coverage falls as the trial grows, because the distance between targets does not shrink with $n$. Here the half-width of the identified interval is $\simHalfWidth$ percentage points for $\lambda = 1$, and the standard error of MAIC is $\simMaicSeSmall$, $\simMaicSeMid$ and $\simMaicSeBig$ points at $n = 250$, $1{,}000$ and $4{,}000$. Accordingly, targets B to D are covered in at least $\simMaicBcdMin\%$ of samples for $\lambda = 1$ and in the logistic scenario, whereas at $n = 4{,}000$ the coverage for the extremal targets is $\simMaicWorstOneFour\%$ for $\lambda = 1$, $\simMaicWorstLogitFour\%$ in the logistic scenario and $\simMaicWorstTwoFour\%$ for $\lambda = 2$. The unreported joint distribution is a second-order concern for a small trial with moderate heterogeneity and a first-order one for a large trial or a pooled evidence base.

We also see that the union interval keeps its level. With one candidate term its coverage for target A and for the extremal targets is at least $\simUnionMinSmall\%$ in all twenty configurations, including point identification, and with five terms it is at least $\simUnionMinFull\%$. The lowest value occurs at $\lambda = 2$ and $n = 4{,}000$, where the single term leaves out a part of the non-linearity, the shortfall that \eqref{eq:sieve} bounds. The union intervals are longer than the MAIC interval, by about $\simLenSmall\%$ with one candidate term and $\simLenFull\%$ with five at $\lambda = 0$, which is the price of not assuming that the conditional effect is linear in the reported features. When the effect is not linear, however, the interval with one candidate term is between $\simOracleSmallLo\%$ shorter and $\simOracleSmallHi\%$ longer than the oracle interval, and the interval with five terms is $\simOracleFullLo$ to $\simOracleFullHi\%$ longer, where the excess falls as $n$ and $\lambda$ grow. Most of the difference in length from MAIC is therefore the width of the identified set and not a cost of the method.

First, $\mathrm{CI}_0$, which uses the logical limits of the joint proportion and no floor, covers the extremal targets in at least $\simLogicMin\%$ of samples and is on average $\simLogicExtra\%$ longer than $\mathrm{CI}_\cup$ when the effect is not linear. Thus, an analysis with no sensitivity parameter is available at moderate cost. Second, the working model has to contain the terms through which the effect is non-linear. The intervals of the model that omits the interaction do not respond to the non-linearity, and their coverage for the extremal targets falls to $\simWrongMin\%$ at $\lambda = 2$ and $n = 4{,}000$ (Table~S12). Third, the doubly robust endpoints are centered on attainable values, as Theorem~\ref{thm:efficient}(iii) states, but at these sample sizes they are pulled toward the center, and at point identification the upper endpoint falls below the lower one in about half of the samples (Table~S13). We therefore recommend the plug-in bounds with $\mathrm{CI}_\cup$ and a small prespecified working model, and the doubly robust endpoints as a check in large trials.

\section{Illustration With Simulated Trial Data}
\label{sec:application}

The data in this section are simulated. We use them to illustrate the analysis of a comparison of the kind that motivated this work, and they are not results of a trial. The source trial is a sample of $\appN$ patients from the synthetic population of Section~\ref{sec:numerical} in the scenario $\lambda = 2$, randomized between active treatment and placebo, with an EASI-75 response of $\appRespActive\%$ on active treatment and $\appRespControl\%$ on placebo. The comparator trial is represented by the eight summaries of that section and by an assumed placebo-adjusted response of $\appThreshold\%$, with standard error $\appThresholdSe$. The question is whether the effect of the source treatment in the comparator's population exceeds it.

\emph{What the summaries force.} The summaries give $\hat\Delta^2 = \appDeltaSq$. Thus, no weighting that matches them can retain more than $\appEssBound\%$ of the sample, non-negative weights at most $\appEssMax\%$, and MAIC retains $\appEssMaic\%$. The MAIC estimate is $\appMaic\%$ ($95\%$ interval $\appMaicLo$ to $\appMaicHi$) and the regression estimate is $\appReg\%$.

\begin{figure}[t]
\centering
\includegraphics[width=0.64\textwidth]{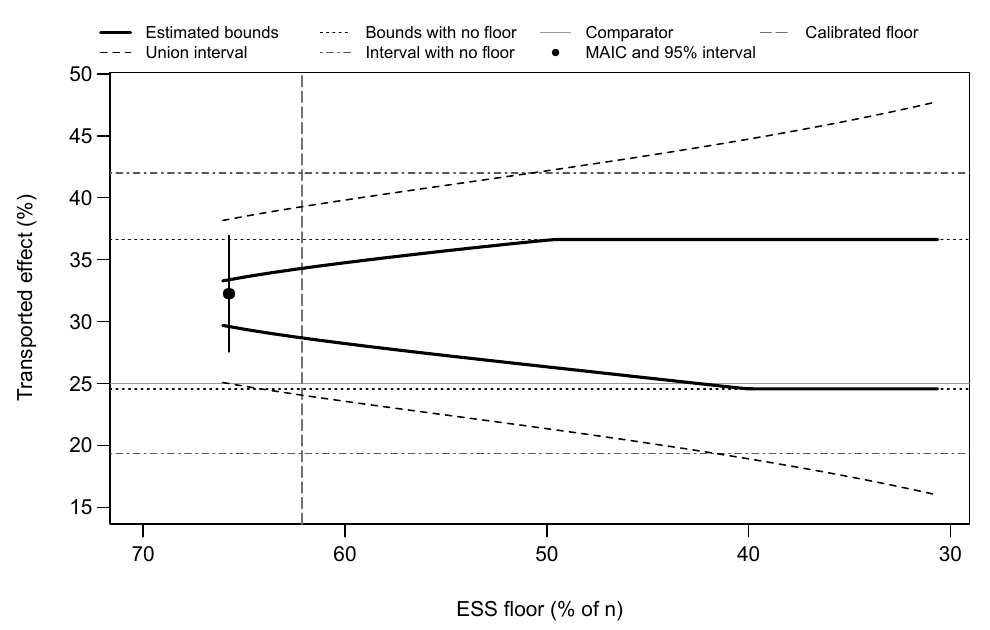}
\caption{Illustration with simulated data: estimated bounds and limits of the union interval as a function of the ESS floor, with the bounds and the interval $\mathrm{CI}_0$ that use no floor. The point with a bar is the MAIC estimate with its $95\%$ interval, the gray line is the comparator's reported effect, and the vertical line is the calibrated floor.}
\label{fig:app}
\end{figure}

\emph{Bounds.} With the prespecified working model, which adds the interaction of prior therapy with vIGA-AD 4 to the reported features, the estimated bounds at a floor of $50\%$ of $n$ are $[\appLfifty\%,\ \appUfifty\%]$, with union interval $[\appCiLofifty\%,\ \appCiHififty\%]$ (Table~\ref{tab:app}). The estimate of $\sigma_\perp$ is $\appSigma$ percentage points, with standard error $\appSigmaSe$. The two reconstructed populations differ in the feature that the model identifies as an effect modifier and that is not reported. More precisely, the proportion of target patients who are both previously treated and vIGA-AD 4 is $\appCellL$ in the least favorable reconstruction and $\appCellU$ in the most favorable, against $\appCellMaic$ under MAIC and $\appCellSource$ in the source. These values are at or near the logical limits of that proportion, $\appFrechetLo$ and $\appFrechetHi$, so the floor matters little below $50\%$. With no floor the bounds are $[\appLnone\%,\ \appUnone\%]$ and $\mathrm{CI}_0$ is $[\appCiLonone\%,\ \appCiHinone\%]$ (Figure~\ref{fig:app}). At the floor calibrated on a simulated bank of completed trials, $\appCalFloor\%$ of $n$, the bounds are $[\appCalL\%,\ \appCalU\%]$ and the union interval is $[\appCalCiLo\%,\ \appCalCiHi\%]$ (Section~S9.5). A working model with five candidate terms gives $[\appRichL\%,\ \appRichU\%]$ at the $50\%$ floor, whereas a model with the same four additional terms but without the interaction gives $[\appDropL\%,\ \appDropU\%]$. Thus, the candidate terms have to be chosen on subject-matter grounds before the analysis.

\begin{table}[t]
\centering
\caption{Illustration with simulated data: estimates of the transported placebo-adjusted EASI-75 response (\%) with $95\%$ confidence intervals, and estimates of $R_g\sigma_\perp$ (percentage points) for five candidate additional summaries.}
\label{tab:app}
\small
\setlength{\tabcolsep}{4pt}
\begin{tabular}{@{}lccc@{}}
\toprule
Method & Estimate or bounds & $95\%$ interval & $\mathrm{CI}_{\mathrm{W}}$ \\
\midrule
MAIC & $32.3$ & $[27.6,\ 37.0]$ & \\
Regression on the reported features & $31.3$ & $[26.8,\ 35.8]$ & \\
BDR, interaction term, floor $50\%$ & $[26.4,\ 36.6]$ & $[21.4,\ 42.2]$ & $[21.5,\ 41.9]$ \\
BDR, interaction term, no floor & $[24.6,\ 36.6]$ & $[19.4,\ 42.0]$ &  \\
BDR, five terms, floor $50\%$ & $[26.3,\ 36.8]$ & $[21.4,\ 42.5]$ & $[21.5,\ 42.2]$ \\
BDR, four terms, no interaction, floor $50\%$ & $[30.9,\ 32.3]$ & $[25.5,\ 37.6]$ & $[25.8,\ 37.5]$ \\
\midrule
Candidate additional summary & Estimate of $R_g\sigma_\perp$ & SE & \\
\midrule
Proportion with prior therapy and vIGA-AD 4 & $-7.0$ & $1.7$ & \\
Proportion with EASI above 30 and vIGA-AD 4 & $-1.0$ & $1.9$ & \\
Mean of EASI among patients with prior therapy & $-0.9$ & $1.7$ & \\
Proportion female with prior therapy & $0.8$ & $1.8$ & \\
Standard deviation of BSA & $0.5$ & $2.0$ & \\
\bottomrule
\multicolumn{4}{@{}l@{}}{\footnotesize $95\%$ interval: $\mathrm{CI}_\cup$ for rows with a floor, $\mathrm{CI}_0$ for the row with no floor.}
\end{tabular}
\end{table}

\emph{Comparison with the comparator.} \appBreakdownText

\emph{Which further summary to seek.} Table~\ref{tab:app} also ranks five candidate additional summaries by the estimate of $R_g\sigma_\perp$ described after Theorem~\ref{thm:value}. The proportion of patients with both prior therapy and vIGA-AD 4 stands out, with an estimate of $\appGammaTop$ percentage points (standard error $\appGammaTopSe$), whereas no other estimate exceeds $\appGammaOtherZ$ standard errors in absolute value.

\section{Closing Remarks}
\label{sec:discussion}

In this article we show that published aggregate data identify the effect of a treatment in the target population only when the conditional effect is linear in the reported features, apart from boundary cases. Otherwise they identify a set, a chord of a convex body, whose length is governed by the square root of the divergence that the summaries do not account for and by the effect heterogeneity that they cannot see. For a submission that already contains a MAIC, our results suggest five additions that need no further data: $\Delta^2$ and the largest attainable ESS, the bounds as a function of the ESS floor with confidence limits and the MAIC ESS marked, the breakdown ESS for the decision threshold, the two extremal reconstructions summarized by the unreported features on which they differ most, and the ranking of candidate additional summaries.

The method has limitations. It addresses one source of ambiguity only, the unreported joint distribution of measured covariates, and it rests on conditional transportability, which these data cannot verify. The supplement gives a wider bound that dispenses with it (Section~S3.8). The floor is a sensitivity parameter that has to be argued for. Pairs of completed trials with IPD allow it to be calibrated for a given working model and the intervals to be checked against an observed effect (Section~S9), if the working model holds and the new comparison resembles those pairs. Inference is for the bounds under a prespecified working model. A small model that contains the relevant interaction gives intervals of nearly oracle length, whereas a model that omits it gives intervals that do not respond to the non-linearity. The efficient estimator of Theorem~\ref{thm:efficient} in principle removes the dependence on a working model, but it needs larger trials than usual. It remains to construct a uniformly valid interval on the sharp bounds, and intervals that adapt to the unknown size of $\sigma_\perp$ or allow for the bias of a working model \citep{armstrong2018}. The theory is for means on the additive scale, on which prognostic factors are in general effect modifiers, so Assumption~\ref{ass:transport} asks more than its analog on a logit or log-hazard scale. Other effect measures need the joint identified set of the arm-specific means and the assumption that both arm-specific regressions transport. A marginal hazard ratio is not an average of individual effects, so its bounds need a different argument, which we leave for future work together with networks of trials. Target strata that the source protocol excludes need further assumptions (Section~S7).

\bigskip
\noindent\textbf{Supplementary material.} The supplement is a separate document, posted with this paper as an ancillary file. It contains further related work, other restrictions on the weights, additional identification and geometric results, proofs of all results, details of estimation and inference, additional numerical results, target strata outside the source support, and the treatment of published outcomes, censored event times and several comparator trials. The R code that reproduces every number, table and figure is available from the authors.

\spacingset{1.2}

\end{document}